\documentclass[aps,prl,twocolumn,superscriptaddress,longbibliography]{revtex4-2}
\usepackage{amsmath, amsthm}
\usepackage{keyval}
\usepackage{graphicx,latexsym}
\usepackage{dcolumn}
\usepackage{bm}
\usepackage{color}
\usepackage{ulem} % strikeout \sout
\usepackage{hyperref}
\usepackage{xr}

\definecolor{magenta}{rgb}{1,0,1}
\usepackage{color}

\hypersetup{
    colorlinks=true, 
    linktoc=all,   
    linkcolor=blue,  
}

\begin{document}
\title{Resolving the $A$-pocket mystery in infinite-layer nickelates from first principles calculations and X-ray absorption spectroscopy
}
\author{Zheting Jin}
\affiliation{Department of Applied Physics, Yale University, New Haven, Connecticut 06520, USA}
\author{Dung Vu}
\affiliation{Department of Applied Physics, Yale University, New Haven, Connecticut 06520, USA}
\author{Wenzheng Wei}
\affiliation{Department of Applied Physics, Yale University, New Haven, Connecticut 06520, USA}
\author{Sangjae Lee}
\affiliation{Department of Applied Physics, Yale University, New Haven, Connecticut 06520, USA}
\author{Frederick Walker}
\affiliation{Department of Applied Physics, Yale University, New Haven, Connecticut 06520, USA}
\author{Charles Ahn}
\affiliation{Department of Applied Physics, Yale University, New Haven, Connecticut 06520, USA}
\affiliation{Department of Physics, Yale University, New Haven, Connecticut 06520, USA}
\affiliation{Department of Mechanical Engineering and Materials Science, Yale University, New Haven, Connecticut 06520, USA}
\author{Sohrab Ismail-Beigi}
\thanks{Contact: sohrab.ismail-beigi@yale.edu}
\affiliation{Department of Applied Physics, Yale University, New Haven, Connecticut 06520, USA}
\affiliation{Department of Physics, Yale University, New Haven, Connecticut 06520, USA}
\affiliation{Department of Mechanical Engineering and Materials Science, Yale University, New Haven, Connecticut 06520, USA}
\date{\today}

\begin{abstract}
Persistent 3D electron pockets at the $A$ point in infinite-layer nickelates have hosted long-standing debates on their physical origin. Using density-functional calculations on five representative infinite-layer nickelates together with Ni $K$-edge x-ray absorption spectroscopy, 
we show that this pocket originates from an interlayer bonding combination of adjacent Ni $4p_z$ orbitals. The resulting real-space charge density has interstitial-$s$-like symmetry, showing that the previous interstitial-$s$ description is an effective representation of the Ni-$4p_z$ bonding state rather than a distinct microscopic orbital. This assignment naturally explains the weak correlation effects on the $A$-pocket.
A minimal five-band model composed of Ni $d_{x^{2}-y^{2}}, d_{z^{2}}, p_z$ and O $2p_{\sigma}$ orbitals accurately reproduces the low-energy band dispersions across the family. 
Polarization-resolved X-ray spectra further support the presence of Ni $4p_z$ weight just above EF, aligning with our calculated Ni $4p$-projected density of states.
Because the $A$-pocket barely hybridizes with the strongly correlated in-plane orbitals, we argue that superconductivity in the nickelates should emerge primarily from the quasi-two-dimensional three-band manifold of Ni $3d_{x^{2}-y^{2}}$ and O $2p_{\sigma}$ states, while the Ni $p_z$ derived pocket acts mainly as an inert charge reservoir.
Our results provide a unified microscopic picture of the electronic structure and lay the foundation for disentangling the pairing mechanism in superconducting nickelates.
\end{abstract}

\maketitle

Infinite‐layer nickelates, $R$NiO$_2$ (rare earth $R$=$\mathrm{La},\mathrm{Nd},\ldots$), have risen to prominence as possible structural and electronic counterparts of the cuprate superconductors after superconductivity was observed in hole-doped NdNiO$_2$~\cite{li2019superconductivity, botana2020similarities}.  Structurally analogous to infinite-layer cuprates, these nickelates host Ni$^{1+}$ ions with a nominal $3d^9$ electronic configuration, paralleling  Cu$^{2+}$ 3$d^9$ in cuprates~\cite{sakakibara2020model, kitatani2020nickelate, nomura2022superconductivity}. However, several salient contrasts have emerged.  While cuprate superconductivity is understood to be quasi-two-dimensional, originating from strong electron correlation on the CuO$_2$ planes, the nickelates display three-dimensional electronic contributions and might involve out-of-plane orbitals in their superconductivity~\cite{lechermann2020multiorbital, kang2021optical, kapeghian2020electronic, adhikary2020orbital, botana2020similarities}. Furthermore, the charge reservoir layers in cuprates play minimal roles near the Fermi level, whereas the charge reservoir layers in nickelates notably influence superconducting properties, causing substantial variation depending on the choice of rare-earth ion~\cite{lu2021magnetic, hepting2020electronic, vu2026reentrant}. These distinctions challenge the use of the single-band cuprate paradigm in nickelates, highlighting the need to consider multi-orbital, three-dimensional models to capture the essential physics of the nickelate family.

Angle‐resolved photoemission spectroscopy (ARPES) has measured the low-energy band structure of infinite‐layer nickelates with full three-dimensional momentum resolution \cite{sun2025electronic,ding2024cuprate}.  In superconducting La$_{0.8}$Sr$_{0.2}$NiO$_2$ thin films, ARPES reveals two key features: (i) a large, quasi–two–dimensional Fermi‐surface cylinder derived mostly from Ni $3d_{x^2-y^2}$ orbitals \cite{rossi2021orbital} and (ii) a small, three‐dimensional electron pocket at the Brillouin‐zone corner~\cite{sun2025electronic}.  This corner pocket is absent in the $k_z=0$ plane but is visible for $k_z=\pi$ near the $A=(\pi,\pi,\pi)$ corner point, indicating its origin from out‐of‐plane bands~\cite{sun2025electronic}.  While the Ni $3d_{x^2-y^2}$ band is strongly renormalized by correlation effects, closely resembling cuprate behavior, the $A$-pocket shows little or no renormalization~\cite{sun2025electronic}.  The same dichotomy is observed in La$_{0.8}$Ca$_{0.2}$NiO$_2$, its parent compound LaNiO$_2$~\cite{ding2024cuprate}, and NdNiO$_2$~\cite{li2025observation}.

Theoretical work largely corroborates the two–component picture while debating the exact nature of low-energy bands at the Fermi level \cite{si2024closing, gu2020hybridization}.  Density–functional theory (DFT) calculations for the non-magnetic phase consistently reproduce a quasi-two-dimensional Ni-$3d_{x^2-y^2}$ cylindrical Fermi surface together with a three-dimensional electron pocket at the Brillouin-zone $A$ point, in agreement with ARPES \cite{jiang2019electronic, been2021trends}.  Earlier DFT studies reported a tiny electron pocket at $\Gamma$, which is not observed experimentally, originating from hybridized Ni-$d_{z^{2}}$ and rare-earth $d$ orbitals \cite{botana2020similarities, nomura2019formation}.  This false prediction of the $\Gamma$ pocket can be removed by including electron interaction effects that renormalize the bandwidth and lift the $\Gamma$ pocket above the Fermi level, while,  notably, the dispersion of the $A$-pocket remains essentially unchanged \cite{si2024closing}.  The negligible interaction effect on the $A$-pocket disfavors scenarios where it has dominant Ni-$3d$ or rare-earth $5d$ or $4f$ character.
%\blue{\sout{[Trying to rewrite in below, probably no need to explain the prior literature too much]Existing analyses, often based on reduced Wannier descriptions, have described the $A$-pocket bands as an interstitial $s$-like orbital centered in the apical-oxygen-vacancy region between adjacent Ni ions along the $c$ axis, with possible hybridization with rare-earth $d_{xy}$-derived states \cite{nomura2022superconductivity}. Some works proposed an electride-like scenario for the interstitial $s$-like orbital, where topotactic reduction leaves charge partially localized in the apical-oxygen-vacancy region \cite{foyevtsova2023distinct}. However, the microscopic origin of the charges in that region is not yet fully understood. }}
Existing analyses, often based on reduced Wannier descriptions, have described the $A$-pocket bands as an interstitial $s$-like orbital centered in the apical-oxygen-vacancy region between adjacent Ni ions along the $c$ axis \cite{nomura2022superconductivity, foyevtsova2023distinct}. This description captures the spatial symmetry of the pocket but leaves its microscopic atomic origin unclear. Below, we show that this interstitial-$s$-like charge density arises microscopically from the bonding combination of neighboring Ni $4p_z$ orbitals. Thus, the interstitial-$s$ description is an effective low-energy representation of the Ni-$4p_z$ bonding state, rather than a distinct orbital assignment. This resolves the apparent ambiguity in the $A$-pocket’s orbital character and explains why it is weakly affected by correlations compared with the Ni $d_{x^2-y^2}$ band. 

%%%%%%%%%%% FIGURE %%%%%%%%%%%%%%%%%%%%%%%%%%%%%%%%%%%
\begin{figure*}[t]
\begin{center}
\includegraphics[scale=0.53]{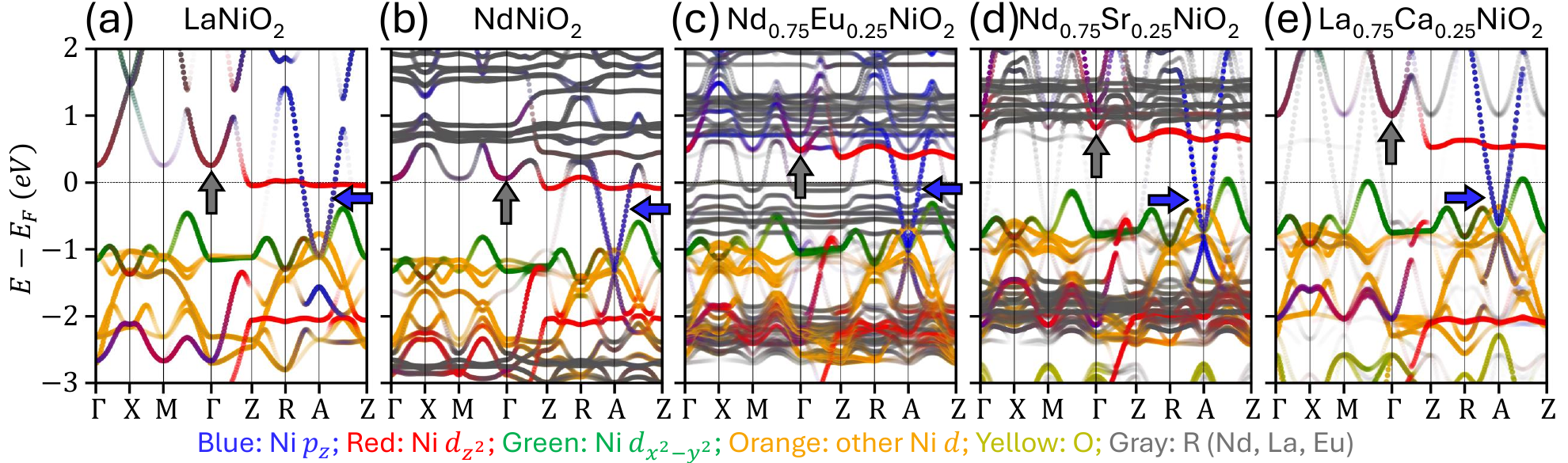}
\end{center}
\caption{  
The C-AFM ground-state unfolded band structures in the infinite-layer nickelates (a) LaNiO$_2$, (b) NdNiO$_2$, (c) Nd$_{0.75}$Eu$_{0.25}$NiO$_2$, (d) Nd$_{0.75}$Sr$_{0.25}$NiO$_2$, and (e) La$_{0.75}$Ca$_{0.25}$NiO$_2$. Blue horizontal arrows highlight the electron pockets from Ni-$4p_z$ near the $A$ point, while gray vertical arrows point at the band bottom at $\Gamma$ (composed of R-$d_{z^2}$ and Ni-$d_{z^2}$). R represents the summed projection weights for the A-site cation(s) La, Nd, and/or Eu, depending on the composition, while Ca and Sr do not have strong projection weights near the Fermi level. 
}
\label{fig:variances}
\end{figure*}
%%%%%%%%%%%%%%%%%%%%%%%%%%%%%%%%%%%%%%%%%%%%%%%%%%%%%%

Here, we revisit the orbital decomposition of the bands crossing the Fermi level from both theoretical and experimental points of view. Using DFT SCAN functional  \cite{sun2015strongly} calculations with the VASP software \cite{kresse1996efficiency, kresse1996efficient}, we study five representative infinite-layer nickelates: LaNiO$_2$, NdNiO$_2$, Nd$_{0.75}$Eu$_{0.25}$NiO$_2$, Nd$_{0.75}$Sr$_{0.25}$NiO$_2$, and La$_{0.75}$Ca$_{0.25}$NiO$_2$, which include undoped parent phases and hole-doped compositions.  We find that, regardless of the doping level or magnetic order, the $A$-point electron pocket originates from interlayer bonding combinations of Ni-$4p_z$ orbitals.  Ni $K$-edge linear dichroism X-ray absorption spectroscopy (XLD) corroborates this assignment: a pronounced pre-edge peak attributable to Ni-$p_z$ states is observed just above $E_F$ with out-of-plane polarization. Other higher-energy features in the spectrum agree quantitatively with our calculations as well.  Finally, motivated by the cuprate analogy, we argue that spin fluctuations renormalize the quasi-two-dimensional Ni-$d_{x^2-y^2}$ cylinder and remove static long-range antiferromagnetic order, so that the Fermi surface can be captured (approximately) by non-magnetic DFT calculations. Hence, we provide a straightforward framework for the low-energy electronic structure of the infinite-layer nickelate family, which should aid further work and analysis in this subfield.

All DFT calculations were performed in a $\sqrt{2}\times\sqrt{2}\times 2$ supercell, which accommodates key magnetic orders while allowing one of the four rare-earth sites to be replaced by a dopant ion (25\% nominal doping).  Detailed crystal structures are included in Appendix B. 
Employing the SCAN functional with fully self-consistent spin–orbit coupling, we find that the predicted ground state of every compound is C-type antiferromagnetic (C-AFM): Ni moments align antiferromagnetically within the NiO$_2$ plane and ferromagnetically along the out-of-plane direction.  The rare-earth ions (Nd or Eu)  magnetize and adopt the same C-AFM arrangement. These all agree with previous DFT studies~\cite{zhang2021magnetic}.

Next, we construct a comprehensive tight-binding model by projecting the Kohn-Sham (SCAN) Hamiltonian onto a maximally localized Wannier basis \cite{marzari1997maximally} using the Wannier90 software \cite{pizzi2020wannier90}. The Wannier basis includes rare-earth ($R$) $5d$ and $4f$, Ni $3d$ and $4p_z$, and O $2p$ orbitals.  This 96-band Wannierization describes bands in a large energy window from $E_F-7$eV to at least $E_F+4$eV with high accuracy, including all bands near the Fermi energy (Appendix C).  
Figure~\ref{fig:variances} displays the unfolded band structures of the five compounds in the primitive Brillouin zone in the C-AFM state, with orbital characters color-coded and their spectral weights indicated by transparency.  Since the NiO$_2$ planes are essentially identical across the series, the Ni–O derived bands show nearly the same dispersions with rigid shifts that follow the doping level. By contrast, the rare-earth contributions (gray) vary markedly due to the change in atomic identity.

Figures~\ref{fig:variances}(a) and \ref{fig:variances}(b) present the undoped compounds LaNiO$_2$ and NdNiO$_2$, respectively.  
In both materials, the Fermi surfaces exhibit a strong dependence on $k_z$: in the $k_z=0$ plane ($\Gamma$-X-M path), no band crosses the Fermi level. There is a conduction band above $E_F$ characterized by rare-earth $R$-$d$ and Ni-$3d_{z^{2}}$ orbitals (gray arrows), and its band bottom is lifted up further by interaction effects \cite{si2024closing}.
By contrast, in the $k_z=\pi$ plane (Z-R-A path), the electron pocket around the $A$ point (blue arrows) is steeply dispersive: its minimum is more than $1$ eV below $E_F$ and yields a robust three-dimensional band observed by ARPES~\cite{ding2024cuprate,sun2025electronic}. While the pocket's band minimum overlaps with other bands, we can analyze this band cleanly at a slightly displaced $k$-point $\mathbf{k}=(0.8\pi/a,\,0.8\pi/b,\,\pi/c)$ (pointed by blue arrows). The Wannier projections at that point reveal that this band is dominated by Ni-$4p_z$ character (57\%), with smaller contributions from Ni-$3d$ (23\%), rare-earth orbitals (12\%), and O-$2p$ states (8\%), while in-plane orbitals are essentially absent: the combined weight of Ni-$3d_{x^{2}-y^{2}}$ and O-$2p_{\sigma}$ is below $0.01\%$.  
%\blue{\sout{[[Old version here: Trying to soften a bit... because it's non-zero.] Thus, the $A$-pocket functions solely as a charge reservoir for the quasi-two-dimensional states without directly hybridizing with them. ]}}
Thus, the $A$-pocket has negligible direct hybridization with the quasi-two-dimensional Ni $d_{x^2-y^2}$/O $2p_{\sigma}$ manifold and should act primarily as a charge reservoir rather than as part of the strongly correlated in-plane states.

Figures~\ref{fig:variances}(c)–(e) compare three hole-doped variants of LaNiO$_2$ and NdNiO$_2$.  
Among them, Nd$_{0.75}$Eu$_{0.25}$NiO$_2$ exhibits the smallest energy shift of NiO$_2$ bands, reflecting its lower effective hole doping.  The lower doping arises from the mixed valence of Eu, which averages to Eu$^{2.5+}$ in experiment \cite{wei2023superconducting}, so each Eu dopant injects only $\approx 0.5$ holes into the NiO$_2$ plane.  Eu substitution also contributes a set of flat $4f$ bands that lie close to $E_F$.  Each Sr$^{2+}$ and Ca$^{2+}$ dopant, in contrast, efficiently donates one hole to the systems. 
Regardless of the precise doping level, all three compounds display similar energy shifts: the hybridized $\Gamma$ pocket is driven far above the Fermi level (gray arrows), whereas the electron pocket at the $A$ point remains intact (blue arrows).  The survival of this $A$-pocket across the full doping range is in excellent agreement with ARPES measurements~\cite{ding2024cuprate}.

%%%%%%%%%%% FIGURE %%%%%%%%%%%%%%%%%%%%%%%%%%%%%%%%%%%
\begin{figure}[t]
\begin{center}
\includegraphics[scale=0.43]{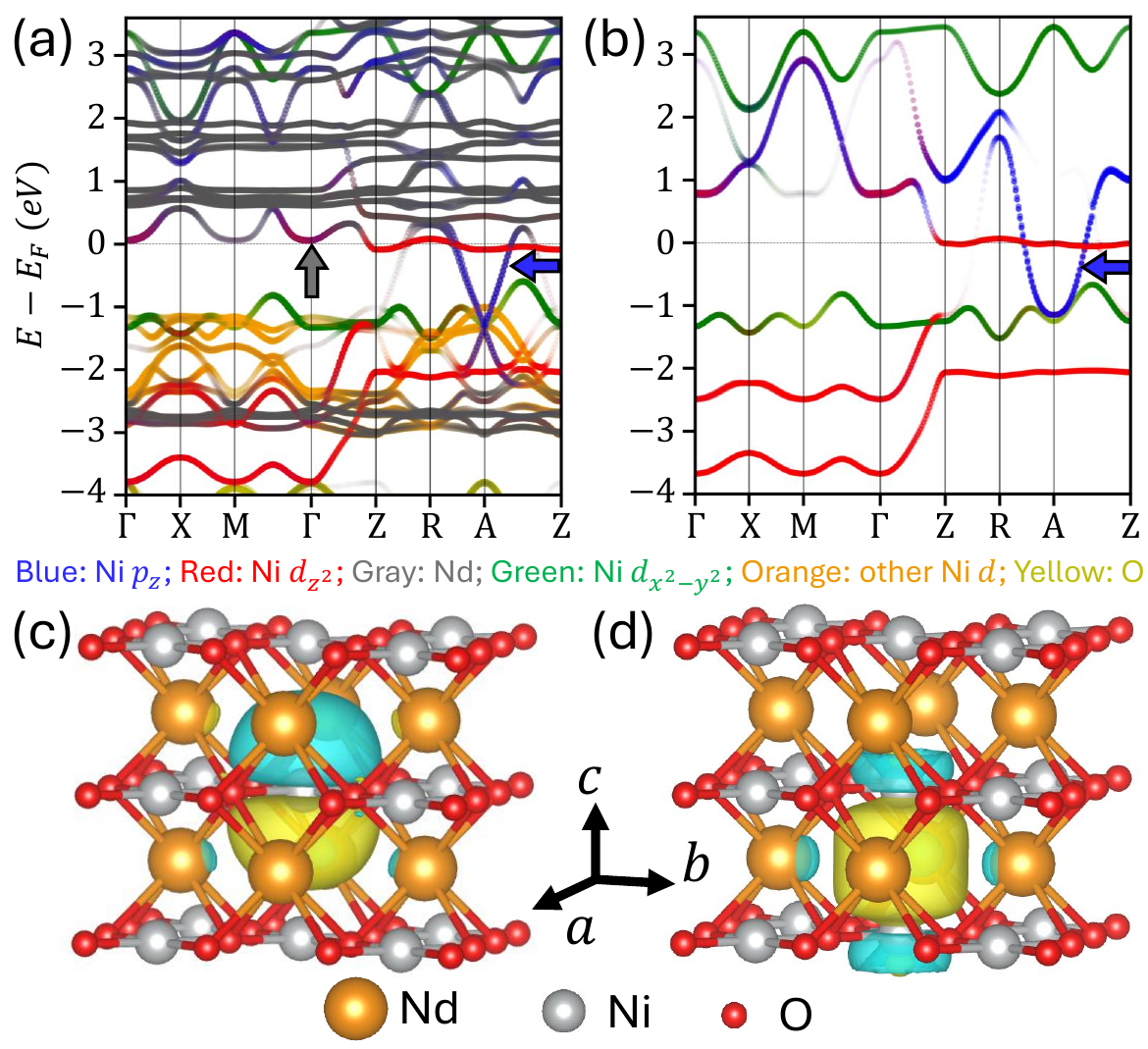}
\end{center}
\caption{  
The C-AFM state in pure NdNiO$_2$. (a) Projected band structure computed from the full Wannier model, with different Wannier orbitals indicated by distinct colors. (b) Corresponding band structure computed within a reduced subspace consisting of O $p_\sigma$, Ni $d_{z^2}$, $d_{x^2 - y^2}$, and $p_z$ orbitals. (c) Isosurface of the Ni $p_z$-like Wannier orbital. (d) Isosurface of the electron pocket wavefunction extracted from (b) near the A point at $(0.8\pi/a,\, 0.8\pi/b,\, \pi/c)$.
}
\label{fig:bands}
\end{figure}
%%%%%%%%%%%%%%%%%%%%%%%%%%%%%%%%%%%%%%%%%%%%%%%%%%%%%%

Armed with the above detailed view, we now construct a minimal effective Hamiltonian for the low-energy bands to clarify their physical nature.  We retain only the Ni $3d_{z^{2}}$, Ni $4p_{z}$, Ni $3d_{x^{2}-y^{2}}$, and O $2p_{\sigma}$ Wannier functions, yielding a five-band model composed of two out-of-plane and three in-plane orbitals.  
Figs.~\ref{fig:bands}(a,b) compare the 24-band to the 5-band Wannier models for NdNiO$_2$.  The quasi-two-dimensional bands formed by Ni $d_{x^{2}-y^{2}}$ and O $p_{\sigma}$ states are essentially unchanged, reflecting their negligible hybridization with the discarded orbitals and reaffirming their cuprate-like character.  The out-of-plane bands, now built solely from Ni $d_{z^{2}}$ and Ni $p_{z}$ states, also track the original dispersions closely. Minor deviations and renormalization of the $A$-pocket appear when Nd $d/f$ and Ni $d_{xz}$/$d_{yz}$ Wannier orbitals were removed, agreeing with a recent study \cite{verhoff2026orbital}.  Consequently, this simpler 5-band model captures the essential low-energy physics of the infinite-layer nickelates. 

To evaluate the ``interstitial $s$'' scenario proposed in earlier works, we reconstruct the wave function of the $A$-pocket by evaluating the eigenvector of the five-band Hamiltonian at $\mathbf{k}=(0.8\pi/a,\,0.8\pi/b,\,\pi/c)$ (blue arrow in Fig.~\ref{fig:bands}(b)).  The state is dominated by the interlayer Ni-$p_z$–$p_z$ bonding state (about $94\%$) with a minor Ni-$d_{z^{2}}$ admixture ($\sim6\%$); contributions from in-plane orbitals are negligible.  Figure~\ref{fig:bands}(c) shows the Ni $p_z$-like Wannier orbital, and Figure~\ref{fig:bands}(d) visualizes the resulting real-space wave function, obtained by summing the corresponding Wannier functions weighted by the real parts of the eigenvector coefficients (the imaginary parts are an order of magnitude smaller and are omitted). 
%\blue{\sout{[Try to comment on the matrix element from ARPES]The interlayer bonding combination of two Ni $p_z$ orbitals results in a large cloud of amplitude between the Ni, which resembles an interstitial $s$-like orbital. This type of orbital can describe the low-energy (bonding) portion of the band dispersion, but not the entire band. The more complete, and also simpler, description is that the $A$-pocket band is made from superpositions of Ni $4p_z$ states.}}
The interlayer bonding combination of two Ni $4p_z$ orbitals produces a large amplitude between neighboring Ni sites, giving the state the appearance of an interstitial-$s$-like orbital, which shows rotation invariance in $ab$ plane. This explains why earlier low-energy Wannier descriptions identified the pocket as interstitial-$s$-like, and the ARPES matrix-element study found consistent parity \cite{li2025observation}. However, in the atomic-orbital basis, the more microscopic description is that the $A$-pocket is the bonding portion of a Ni $4p_z$-derived band, while the antibonding higher-energy parts cannot be captured by a single isolated interstitial orbital.

%%%%%%%%%%% FIGURE %%%%%%%%%%%%%%%%%%%%%%%%%%%%%%%%%%%
\begin{figure}[t]
\begin{center}
\includegraphics[scale=0.27]{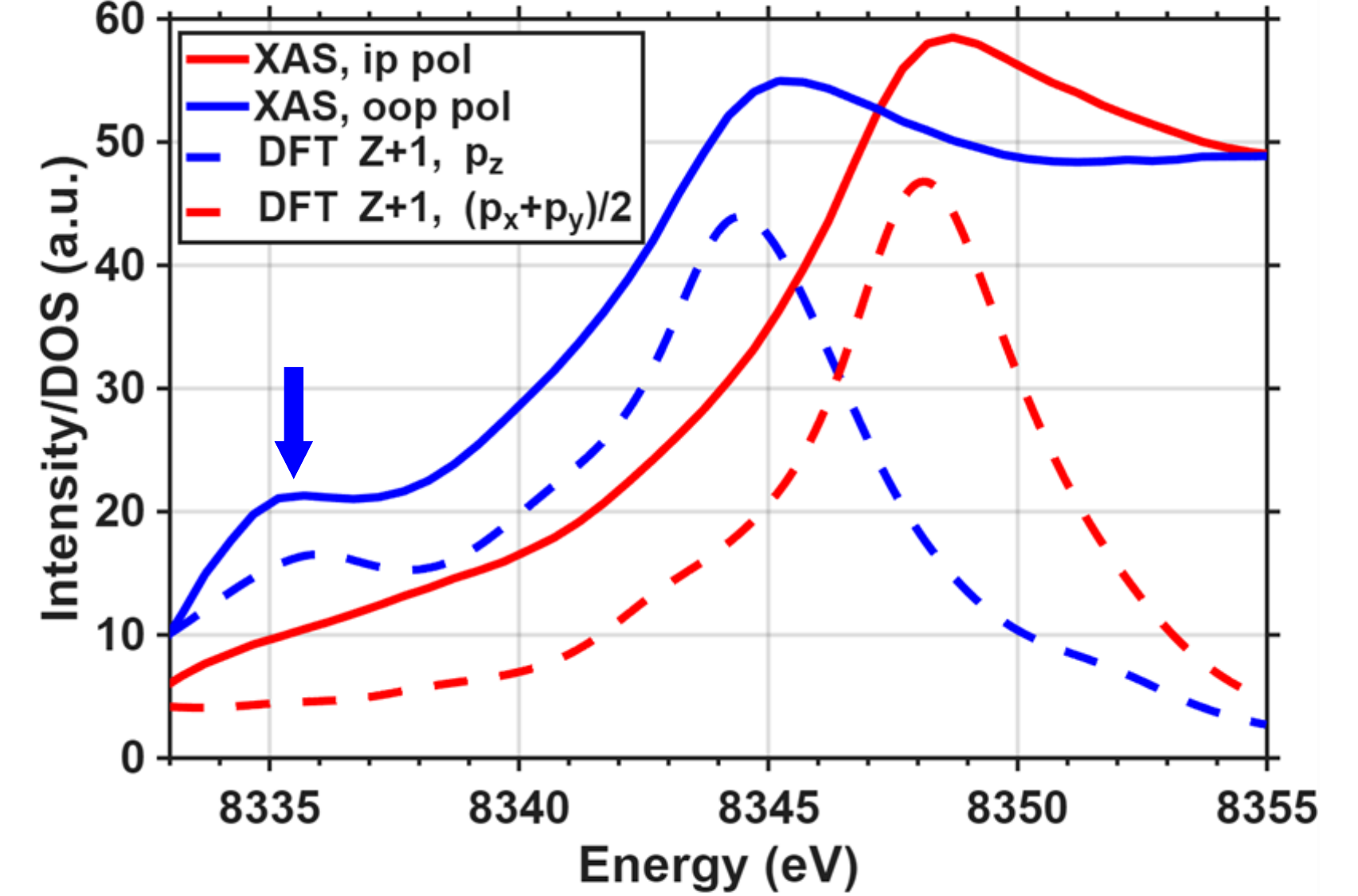}
\end{center}
\caption{  
Ni K-edge X-ray absorption spectra of Nd$_{0.75}$Eu$_{0.25}$NiO$_{2}$ thin films. Red and blue solid curves show experimental spectra acquired with in-plane (ip) and out-of-plane (oop) polarization, respectively. As a comparison, the red and blue dashed curves show the DFT $Z+1$ density of states of Nd$_{0.75}$Eu$_{0.25}$NiO$_{2}$, where one of the four Ni atoms in the $\sqrt{2}\times\sqrt{2}\times 2$ supercell contains a core hole. The blue arrows highlight the weaker-intensity peaks near 8336 eV from the XAS oop polarization and the DFT Ni-$p_z$ DOS.
}
\label{fig:xas}
\end{figure}
%%%%%%%%%%%%%%%%%%%%%%%%%%%%%%%%%%%%%%%%%%%%%%%%%%%%%%

To substantiate the Ni-$p_z$ character of the $A$‐point pocket experimentally, we measured the Ni $K$-edge X-ray absorption spectrum (XAS) of superconducting Nd$_{0.75}$Eu$_{0.25}$NiO$_2$ thin film (see Appendix A for methods).  Theoretically, within the $Z+1$ approximation \cite{plashkevych2000validity, elsasser2001density}, the XAS Ni $K$-edge intensity is proportional to the Ni $p$‐projected DFT density of states (DOS) in the presence of a Ni core hole (simulated by using a Cu pseudopotential with a valence electron removed).  Figure~\ref{fig:xas} shows the measured spectra with the corresponding $Z+1$ DOS for in-plane (ip) and out-of-plane (oop) polarizations, which selectively probe $p_{x,y}$ and $p_z$ states, respectively.  A pronounced dichroism is evident: the dominant ip peak occurs at $\approx 8348$ eV, whereas the main oop feature appears at $\approx 8344$ eV.  Aligning the calculated Fermi level to 8333 eV yields excellent agreement between experiment and theory for both polarizations. In addition, a weaker shoulder (blue arrows in Fig.~\ref{fig:xas}) is present only for oop polarization in both theory and experiment. %\blue{\sout{; its proximity to the Fermi level ($\sim 8333$ eV) indicates a band with dominant Ni-$p_z$ weight crossing the Fermi level, exactly as inferred from our band-structure analysis.}}
Importantly, this feature cannot arise from a $1s\rightarrow d_{z^2}$ quadrupole transition, whose matrix element vanishes for purely oop polarization, while the dipole-allowed $1s\rightarrow p_z$ transition remains finite (see Appendix D). Its proximity to the Fermi level ($\approx 8333$ eV) therefore directly identifies Ni-$p_z$ weight at the Fermi level, consistent with the $A$-point pocket obtained from the band structure.

% %%%%%%%%%%% FIGURE %%%%%%%%%%%%%%%%%%%%%%%%%%%%%%%%%%%
% \begin{figure}[t]
% \begin{center}
% \includegraphics[scale=0.45]{figures/dos.pdf}
% \end{center}
% \caption{  
% Projected density of states (DOS) around the Fermi level. (a) The R-$d_{z^2}$ orbital, where R includes Nd, Eu, Sr, La, and Ca. The dashed curves mark out the undoped infinite-layer nickelates, while the solid curves represent the hole-doped compounds. (b) The Ni-$p_z$ orbital, where DOS is always finite around the Fermi level. 
% }
% \label{fig:dos}
% \end{figure}
% %%%%%%%%%%%%%%%%%%%%%%%%%%%%%%%%%%%%%%%%%%%%%%%%%%%%%%

%%%%%%%%%%% FIGURE %%%%%%%%%%%%%%%%%%%%%%%%%%%%%%%%%%%
\begin{figure}[t]
\begin{center}
\includegraphics[scale=0.42]{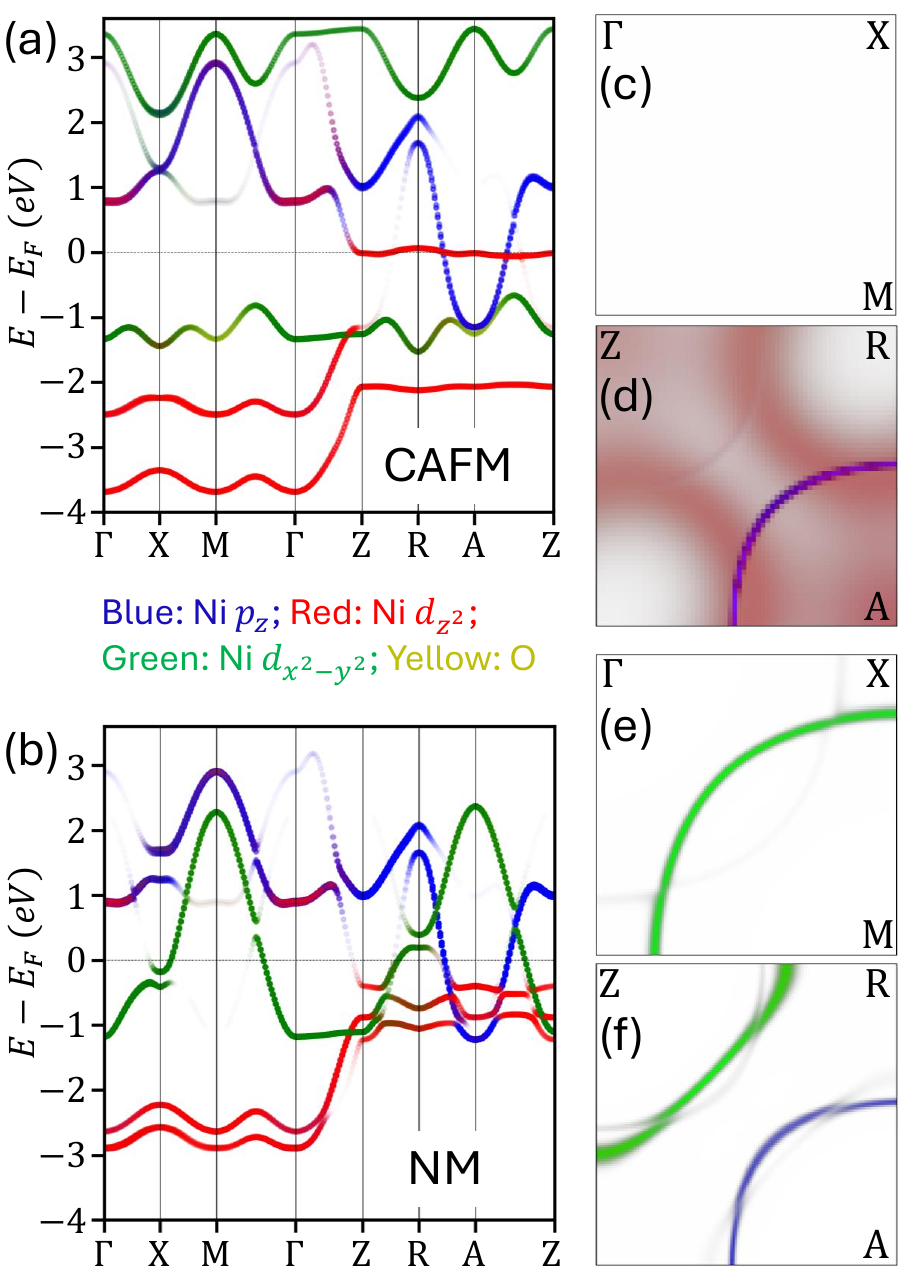}
\end{center}
\caption{  
Projected band structures of the five-band model with (a) the C-AFM state and (b) the nonmagnetic (NM) state. (c), (d) Projected Fermi surfaces corresponding to the C-AFM state in (a). A Gaussian broadening of 30 meV is used. (e), (f) Projected Fermi surfaces corresponding to the NM state in (b). 
}
\label{fig:fs}
\end{figure}
%%%%%%%%%%%%%%%%%%%%%%%%%%%%%%%%%%%%%%%%%%%%%%%%%%%%%%

Up to now, we have been considering the C-AFM DFT ground state.  In reality, infinite-layer nickelates show no long-range magnetic order \cite{ortiz2022magnetic, fowlie2022intrinsic}; experiments instead reveal strong, cuprate-like spin fluctuations \cite{lu2021magnetic, ortiz2022magnetic}. In DFT, one has a strong static staggered potential that gives the AFM order which over-localizes the Ni $d_{x^2-y^2}$ electrons and fails to capture their itinerant nature.  In the five-band spectrum of NdNiO$_2$ [Fig.~\ref{fig:fs}(a)], the DFT AFM gap splits the $d_{x^{2}-y^{2}}$ bands entirely above or below $E_F$, while the upper $d_{z^{2}}$ band is pushed up to the Fermi level.  Consequently, the Fermi surfaces in Figs.~\ref{fig:fs}(c) and \ref{fig:fs}(d) lack the Ni-$d_{x^{2}-y^{2}}$ quasi-2D Fermi surfaces seen experimentally, indicating the need for a fluctuation-renormalized (rather than statically-ordered) description of the low-energy electronic structure.

Ideally, a more rigorous treatment of spin fluctuations and electronic correlations would be required, similar to recent work on cuprates~\cite{jin2024first}. Such approaches generally recover a band structure that resembles the NM DFT spectrum, but renormalized by many-body effects.  To imitate this behavior for NdNiO$_2$ within our five-band model, we enforce an NM solution by averaging the spin-up and spin-down onsite energies.  The resulting dispersion, shown in Fig.~\ref{fig:fs}(b), restores the Ni $d_{x^2-y^2}$ band at the Fermi level and pushes all Ni $d_{z^{2}}$ states below $E_F$.  
The Fermi surfaces obtained from this NM band set are displayed in Figs.~\ref{fig:fs}(e) and \ref{fig:fs}(f).  The Ni-$p_z$ electron pocket at the $A$ point is essentially unchanged, regardless of the magnetic ordering.  At $k_z = 0$ [Fig.~\ref{fig:fs}(e)], we recover the long, hole-like Fermi surface formed mainly by Ni $d_{x^2-y^2}$ orbitals. As $k_z$ approaches $\pi$, these Fermi surfaces become electron-like [Fig.~\ref{fig:fs}(f)].  This evolution is consistent with earlier DFT calculations and with ARPES data~\cite{sun2025electronic}.

As a conclusion, using first‐principles calculations together with Ni $K$-edge x-ray absorption spectroscopy, we have resolved the origin of the electron pocket at the Brillouin-zone $A$ point in infinite-layer nickelates.  Across the entire $R$NiO$_2$ family, independent of doping, this pocket is produced by the interlayer bonding of two Ni $p_z$ orbitals.  This identification subsumes previous ``interstitial-$s$'' descriptions and naturally explains the lack of electron correlation effects on this pocket, in marked contrast to the strongly correlated Ni $d_{x^2-y^2}$ band. Because the $A$-pocket hybridizes negligibly to in-plane orbitals, and given the experimentally established role of strong correlations in the superconductivity in these materials \cite{vu2026reentrant}, we conclude that superconductivity should emerge primarily from the quasi-two-dimensional three-band manifold built from Ni $d_{x^{2}-y^{2}}$ (and possibly O $2p_{\sigma}$) orbitals. 

Theoretical works (Z.J., S.I.) supported by the U.S. National Science Foundation, Division of Materials Research, under award number DMR-2237469, NSF ACCESS supercomputing resources via allocation TG-MCA08X007, and computing resources from Yale Center for Research Computing.
Experimental works (D.V., C.H.A, F.J.W, W.W, S.L) supported by U.S. Department of Energy, Office of Science, Office of Basic Energy Sciences, under award number DE-SC0019211. This research used 6-BM beamline of the National Synchrotron Light Source II, a U.S. Department of Energy (DOE) Office of Science User Facility operated for the DOE Office of Science by Brookhaven National Laboratory under Contract No. DE-SC0012704. We thank Dr. Bruce Ravel for assisting with the XAS experiments at beamline 6-BM at BNL-NSLS II.

\bibliography{v1}

@article{ku2010unfolding,
  title = {{Unfolding First-Principles Band Structures}},
  author = {Ku, Wei and Berlijn, Tom and Lee, Chi-Cheng},
  journal = {Phys. Rev. Lett.},
  volume = {104},
  issue = {21},
  pages = {216401},
  numpages = {4},
  year = {2010},
  month = {May},
  publisher = {American Physical Society},
  doi = {10.1103/PhysRevLett.104.216401},
  url = {https://link.aps.org/doi/10.1103/PhysRevLett.104.216401}
}

@article{brouet2012impact,
  title = {{Impact of the two Fe unit cell on the electronic structure measured by ARPES in iron pnictides}},
  author = {Brouet, V. and Jensen, M. Fuglsang and Lin, Ping-Hui and Taleb-Ibrahimi, A. and Le F\`evre, P. and Bertran, F. and Lin, Chia-Hui and Ku, Wei and Forget, A. and Colson, D.},
  journal = {Phys. Rev. B},
  volume = {86},
  issue = {7},
  pages = {075123},
  numpages = {9},
  year = {2012},
  month = {Aug},
  publisher = {American Physical Society},
  doi = {10.1103/PhysRevB.86.075123},
  url = {https://link.aps.org/doi/10.1103/PhysRevB.86.075123}
}

@article{kresse1996efficiency,
  title={{Efficiency of ab-initio total energy calculations for metals and semiconductors using a plane-wave basis set}},
  author={Kresse, Georg and Furthm{\"u}ller, J{\"u}rgen},
  journal={Computational materials science},
  volume={6},
  number={1},
  pages={15--50},
  year={1996},
  publisher={Elsevier},
  url = {https://www.sciencedirect.com/science/article/abs/pii/0927025696000080}
}

@article{kresse1996efficient,
  title = {{Efficient iterative schemes for ab initio total-energy calculations using a plane-wave basis set}},
  author = {Kresse, G. and Furthm\"uller, J.},
  journal = {Phys. Rev. B},
  volume = {54},
  issue = {16},
  pages = {11169--11186},
  numpages = {0},
  year = {1996},
  month = {Oct},
  publisher = {American Physical Society},
  doi = {10.1103/PhysRevB.54.11169},
  url = {https://link.aps.org/doi/10.1103/PhysRevB.54.11169}
}

@article{kresse1999ultrasoft,
  title = {{From ultrasoft pseudopotentials to the projector augmented-wave method}},
  author = {Kresse, G. and Joubert, D.},
  journal = {Phys. Rev. B},
  volume = {59},
  issue = {3},
  pages = {1758--1775},
  numpages = {0},
  year = {1999},
  month = {Jan},
  publisher = {American Physical Society},
  doi = {10.1103/PhysRevB.59.1758},
  url = {https://link.aps.org/doi/10.1103/PhysRevB.59.1758}
}

@article{sun2015strongly,
  title = {{Strongly Constrained and Appropriately Normed Semilocal Density Functional}},
  author = {Sun, Jianwei and Ruzsinszky, Adrienn and Perdew, John P.},
  journal = {Phys. Rev. Lett.},
  volume = {115},
  issue = {3},
  pages = {036402},
  numpages = {6},
  year = {2015},
  month = {Jul},
  publisher = {American Physical Society},
  doi = {10.1103/PhysRevLett.115.036402},
  url = {https://link.aps.org/doi/10.1103/PhysRevLett.115.036402}
}

@article{marzari1997maximally,
  title = {{Maximally localized generalized Wannier functions for composite energy bands}},
  author = {Marzari, Nicola and Vanderbilt, David},
  journal = {Phys. Rev. B},
  volume = {56},
  issue = {20},
  pages = {12847--12865},
  numpages = {0},
  year = {1997},
  month = {Nov},
  publisher = {American Physical Society},
  doi = {10.1103/PhysRevB.56.12847},
  url = {https://link.aps.org/doi/10.1103/PhysRevB.56.12847}
}

@article{pizzi2020wannier90,
  title={{Wannier90 as a community code: new features and applications}},
  author={Pizzi, Giovanni and Vitale, Valerio and Arita, Ryotaro and Bl{\"u}gel, Stefan and Freimuth, Frank and G{\'e}ranton, Guillaume and Gibertini, Marco and Gresch, Dominik and Johnson, Charles and Koretsune, Takashi and others},
  journal={Journal of Physics: Condensed Matter},
  volume={32},
  number={16},
  pages={165902},
  year={2020},
  publisher={IOP Publishing},
  url = {https://iopscience.iop.org/article/10.1088/1361-648X/ab51ff/meta}
}

@article{lin2011one,
  title = {{One-Fe versus Two-Fe Brillouin Zone of Fe-Based Superconductors: Creation of the Electron Pockets by Translational Symmetry Breaking}},
  author = {Lin, Chia-Hui and Berlijn, Tom and Wang, Limin and Lee, Chi-Cheng and Yin, Wei-Guo and Ku, Wei},
  journal = {Phys. Rev. Lett.},
  volume = {107},
  issue = {25},
  pages = {257001},
  numpages = {5},
  year = {2011},
  month = {Dec},
  publisher = {American Physical Society},
  doi = {10.1103/PhysRevLett.107.257001},
  url = {https://link.aps.org/doi/10.1103/PhysRevLett.107.257001}
}

@article{medeiros2014effects,
  title = {{Effects of extrinsic and intrinsic perturbations on the electronic structure of graphene: Retaining an effective primitive cell band structure by band unfolding}},
  author = {Medeiros, Paulo V. C. and Stafstr\"om, Sven and Bj\"ork, Jonas},
  journal = {Phys. Rev. B},
  volume = {89},
  issue = {4},
  pages = {041407},
  numpages = {4},
  year = {2014},
  month = {Jan},
  publisher = {American Physical Society},
  doi = {10.1103/PhysRevB.89.041407},
  url = {https://link.aps.org/doi/10.1103/PhysRevB.89.041407}
}

@article{tomic2014unfolding,
  title = {{Unfolding of electronic structure through induced representations of space groups: Application to Fe-based superconductors}},
  author = {Tomi\ifmmode \acute{c}\else \'{c}\fi{}, Milan and Jeschke, Harald O. and Valent\'{\i}, Roser},
  journal = {Phys. Rev. B},
  volume = {90},
  issue = {19},
  pages = {195121},
  numpages = {11},
  year = {2014},
  month = {Nov},
  publisher = {American Physical Society},
  doi = {10.1103/PhysRevB.90.195121},
  url = {https://link.aps.org/doi/10.1103/PhysRevB.90.195121}
}

@article{jin2024first,
  title = {{First-Principles Prediction of Structural Distortions in the Cuprates and Their Impact on the Electronic Structure}},
  author = {Jin, Zheting and Ismail-Beigi, Sohrab},
  journal = {Phys. Rev. X},
  volume = {14},
  issue = {4},
  pages = {041053},
  numpages = {25},
  year = {2024},
  month = {Dec},
  publisher = {American Physical Society},
  doi = {10.1103/PhysRevX.14.041053},
  url = {https://link.aps.org/doi/10.1103/PhysRevX.14.041053}
}

@article{jin2025interlayer,
  title = {Interlayer couplings in cuprates: Structural origins, analytical forms, and structural estimators},
  author = {Jin, Zheting and Ismail-Beigi, Sohrab},
  journal = {Phys. Rev. B},
  volume = {111},
  issue = {16},
  pages = {165103},
  numpages = {18},
  year = {2025},
  month = {Apr},
  publisher = {American Physical Society},
  doi = {10.1103/PhysRevB.111.165103},
  url = {https://link.aps.org/doi/10.1103/PhysRevB.111.165103}
}

@article{li2019superconductivity,
  title={Superconductivity in an infinite-layer nickelate},
  author={Li, Danfeng and Lee, Kyuho and Wang, Bai Yang and Osada, Motoki and Crossley, Samuel and Lee, Hye Ryoung and Cui, Yi and Hikita, Yasuyuki and Hwang, Harold Y},
  journal={Nature},
  volume={572},
  number={7771},
  pages={624--627},
  year={2019},
  publisher={Nature Publishing Group UK London}
}

@article{lu2021magnetic,
  title={Magnetic excitations in infinite-layer nickelates},
  author={Lu, Haiyu and Rossi, Matteo and Nag, Abhishek and Osada, Motoki and Li, DF and Lee, K and Wang, BY and Garcia-Fernandez, M and Agrestini, S and Shen, ZX and others},
  journal={Science},
  volume={373},
  number={6551},
  pages={213--216},
  year={2021},
  publisher={American Association for the Advancement of Science}
}

@article{hepting2020electronic,
  title={Electronic structure of the parent compound of superconducting infinite-layer nickelates},
  author={Hepting, Matthias and Li, Danfeng and Jia, CJ and Lu, Haiyu and Paris, E and Tseng, Y and Feng, X and Osada, M and Been, E and Hikita, Y and others},
  journal={Nature materials},
  volume={19},
  number={4},
  pages={381--385},
  year={2020},
  publisher={Nature Publishing Group UK London}
}

@article{ding2024cuprate,
    author = {Ding, Xiang and Fan, Yu and Wang, Xiaoxiao and Li, Chihao and An, Zhitong and Ye, Jiahao and Tang, Shenglin and Lei, Minyinan and Sun, Xingtian and Guo, Nan and Chen, Zhihui and Sangphet, Suppanut and Wang, Yilin and Xu, Haichao and Peng, Rui and Feng, Donglai},
    title = {Cuprate-like electronic structures in infinite-layer nickelates with substantial hole dopings},
    journal = {National Science Review},
    volume = {11},
    number = {8},
    pages = {nwae194},
    year = {2024},
    month = {06},
    issn = {2095-5138},
    doi = {10.1093/nsr/nwae194},
    url = {https://doi.org/10.1093/nsr/nwae194},
}

@article{sun2025electronic,
  title={Electronic structure of superconducting infinite-layer lanthanum nickelates},
  author={Sun, Wenjie and Jiang, Zhicheng and Xia, Chengliang and Hao, Bo and Yan, Shengjun and Wang, Maosen and Li, Yueying and Liu, Hongquan and Ding, Jianyang and Liu, Jiayu and others},
  journal={Science Advances},
  volume={11},
  number={4},
  pages={eadr5116},
  year={2025},
  publisher={American Association for the Advancement of Science}
}

@article{zhang2021magnetic,
  title={Magnetic and f-electron effects in LaNiO2 and NdNiO2 nickelates with cuprate-like 3 dx 2- y 2 band},
  author={Zhang, Ruiqi and Lane, Christopher and Singh, Bahadur and Nokelainen, Johannes and Barbiellini, Bernardo and Markiewicz, Robert S and Bansil, Arun and Sun, Jianwei},
  journal={Communications Physics},
  volume={4},
  number={1},
  pages={118},
  year={2021},
  publisher={Nature Publishing Group UK London}
}

@article{sakakibara2020model,
  title = {Model Construction and a Possibility of Cupratelike Pairing in a New ${d}^{9}$ Nickelate Superconductor $(\mathrm{Nd},\mathrm{Sr}){\mathrm{NiO}}_{2}$},
  author = {Sakakibara, Hirofumi and Usui, Hidetomo and Suzuki, Katsuhiro and Kotani, Takao and Aoki, Hideo and Kuroki, Kazuhiko},
  journal = {Phys. Rev. Lett.},
  volume = {125},
  issue = {7},
  pages = {077003},
  numpages = {6},
  year = {2020},
  month = {Aug},
  publisher = {American Physical Society},
  doi = {10.1103/PhysRevLett.125.077003},
  url = {https://link.aps.org/doi/10.1103/PhysRevLett.125.077003}
}

@article{kitatani2020nickelate,
  title={Nickelate superconductors—a renaissance of the one-band Hubbard model},
  author={Kitatani, Motoharu and Si, Liang and Janson, Oleg and Arita, Ryotaro and Zhong, Zhicheng and Held, Karsten},
  journal={npj Quantum Materials},
  volume={5},
  number={1},
  pages={59},
  year={2020},
  publisher={Nature Publishing Group UK London}
}

@article{lechermann2020multiorbital,
  title = {Multiorbital Processes Rule the ${\mathrm{Nd}}_{1\ensuremath{-}x}{\mathrm{Sr}}_{x}{\mathrm{NiO}}_{2}$ Normal State},
  author = {Lechermann, Frank},
  journal = {Phys. Rev. X},
  volume = {10},
  issue = {4},
  pages = {041002},
  numpages = {14},
  year = {2020},
  month = {Oct},
  publisher = {American Physical Society},
  doi = {10.1103/PhysRevX.10.041002},
  url = {https://link.aps.org/doi/10.1103/PhysRevX.10.041002}
}

@article{kang2021optical,
  title = {Optical Properties of the Infinite-Layer ${\mathrm{La}}_{1\ensuremath{-}x}{\mathrm{Sr}}_{x}{\mathrm{NiO}}_{2}$ and Hidden Hund's Physics},
  author = {Kang, Chang-Jong and Kotliar, Gabriel},
  journal = {Phys. Rev. Lett.},
  volume = {126},
  issue = {12},
  pages = {127401},
  numpages = {7},
  year = {2021},
  month = {Mar},
  publisher = {American Physical Society},
  doi = {10.1103/PhysRevLett.126.127401},
  url = {https://link.aps.org/doi/10.1103/PhysRevLett.126.127401}
}

@article{rossi2021orbital,
  title = {Orbital and spin character of doped carriers in infinite-layer nickelates},
  author = {Rossi, M. and Lu, H. and Nag, A. and Li, D. and Osada, M. and Lee, K. and Wang, B. Y. and Agrestini, S. and Garcia-Fernandez, M. and Kas, J. J. and Chuang, Y.-D. and Shen, Z. X. and Hwang, H. Y. and Moritz, B. and Zhou, Ke-Jin and Devereaux, T. P. and Lee, W. S.},
  journal = {Phys. Rev. B},
  volume = {104},
  issue = {22},
  pages = {L220505},
  numpages = {7},
  year = {2021},
  month = {Dec},
  publisher = {American Physical Society},
  doi = {10.1103/PhysRevB.104.L220505},
  url = {https://link.aps.org/doi/10.1103/PhysRevB.104.L220505}
}

@article{si2024closing,
  title = {Closing in on possible scenarios for infinite-layer nickelates: Comparison of dynamical mean-field theory with angular-resolved photoemission spectroscopy},
  author = {Si, Liang and Jacob, Eric and Wu, Wenfeng and Hausoel, Andreas and Krsnik, Juraj and Worm, Paul and Di Cataldo, Simone and Janson, Oleg and Held, Karsten},
  journal = {Phys. Rev. Res.},
  volume = {6},
  issue = {4},
  pages = {043104},
  numpages = {8},
  year = {2024},
  month = {Nov},
  publisher = {American Physical Society},
  doi = {10.1103/PhysRevResearch.6.043104},
  url = {https://link.aps.org/doi/10.1103/PhysRevResearch.6.043104}
}

@article{nomura2022superconductivity,
  title={Superconductivity in infinite-layer nickelates},
  author={Nomura, Yusuke and Arita, Ryotaro},
  journal={Reports on Progress in Physics},
  volume={85},
  number={5},
  pages={052501},
  year={2022},
  publisher={IOP Publishing}
}

@article{botana2020similarities,
  title = {Similarities and Differences between ${\mathrm{LaNiO}}_{2}$ and ${\mathrm{CaCuO}}_{2}$ and Implications for Superconductivity},
  author = {Botana, A. S. and Norman, M. R.},
  journal = {Phys. Rev. X},
  volume = {10},
  issue = {1},
  pages = {011024},
  numpages = {6},
  year = {2020},
  month = {Feb},
  publisher = {American Physical Society},
  doi = {10.1103/PhysRevX.10.011024},
  url = {https://link.aps.org/doi/10.1103/PhysRevX.10.011024}
}

@article{kapeghian2020electronic,
  title = {Electronic structure and magnetism in infinite-layer nickelates $R{\mathrm{NiO}}_{2}$ ($R=\mathrm{La}\text{\ensuremath{-}}\mathrm{Lu}$)},
  author = {Kapeghian, Jesse and Botana, Antia S.},
  journal = {Phys. Rev. B},
  volume = {102},
  issue = {20},
  pages = {205130},
  numpages = {14},
  year = {2020},
  month = {Nov},
  publisher = {American Physical Society},
  doi = {10.1103/PhysRevB.102.205130},
  url = {https://link.aps.org/doi/10.1103/PhysRevB.102.205130}
}

@article{adhikary2020orbital,
  title = {Orbital-selective superconductivity in a two-band model of infinite-layer nickelates},
  author = {Adhikary, Priyo and Bandyopadhyay, Subhadeep and Das, Tanmoy and Dasgupta, Indra and Saha-Dasgupta, Tanusri},
  journal = {Phys. Rev. B},
  volume = {102},
  issue = {10},
  pages = {100501},
  numpages = {5},
  year = {2020},
  month = {Sep},
  publisher = {American Physical Society},
  doi = {10.1103/PhysRevB.102.100501},
  url = {https://link.aps.org/doi/10.1103/PhysRevB.102.100501}
}

@article{li2025observation,
  title = {Observation of Electridelike $s$ States Coexisting with Correlated $d$ Electrons in ${\mathrm{NdNiO}}_{2}$},
  author = {Li, Chihao and Chen, Yutong and Ding, Xiang and Zhuang, Yezhao and Guo, Nan and Chen, Zhihui and Fan, Yu and Ye, Jiahao and An, Zhitong and Sangphet, Suppanut and Tang, Shenglin and Wang, Xiaoxiao and Huang, Hai and Xu, Haichao and Feng, Donglai and Peng, Rui},
  journal = {Phys. Rev. Lett.},
  volume = {135},
  issue = {11},
  pages = {116501},
  numpages = {8},
  year = {2025},
  month = {Sep},
  publisher = {American Physical Society},
  doi = {10.1103/tptb-8hb4},
  url = {https://link.aps.org/doi/10.1103/tptb-8hb4}
}

@article{vu2026reentrant,
  author = {Vu, Dung and Lee, Hangoo and Nicoletti, Daniele and Wei, Wenzheng and Jin, Zheting and Chichinadze, Dmitry V. and Buzzi, Michele and Li, Wenxin and Yang, Xinhao and Wu, Rongting and Mizzi, Christopher A. and Qian, Tiema and Maiorov, Boris and Suslov, Alexey and He, Yu and Lewandowski, Cyprian and Ismail-Beigi, Sohrab and Walker, Frederick J. and Cavalleri, Andrea and Ahn, Charles H.},
  title = {Re-entrant unconventional superconductivity induced by rare-earth substitution in Nd1-xEuxNiO2 thin films},
  journal = {Nature Communications},
  year = {2026},
  doi = {10.1038/s41467-026-70254-0},
  url = {https://doi.org/10.1038/s41467-026-70254-0},
  issn = {2041-1723}
}

@article{gu2020hybridization,
  title = {A substantial hybridization between correlated {Ni}-d orbital and itinerant electrons in infinite-layer nickelates},
  author = {Gu, Yuhao and Zhu, Sichen and Wang, Xiaoxuan and Hu, Jiangping and Chen, Hanghui},
  journal = {Communications Physics},
  volume = {3},
  pages = {84},
  year = {2020},
  doi = {10.1038/s42005-020-0347-x}
}

@article{jiang2019electronic,
  title = {Electronic structure of rare-earth infinite-layer $R\mathrm{Ni}{\mathrm{O}}_{2}(R=\mathrm{La},\mathrm{Nd})$},
  author = {Jiang, Peiheng and Si, Liang and Liao, Zhaoliang and Zhong, Zhicheng},
  journal = {Phys. Rev. B},
  volume = {100},
  issue = {20},
  pages = {201106},
  numpages = {5},
  year = {2019},
  month = {Nov},
  publisher = {American Physical Society},
  doi = {10.1103/PhysRevB.100.201106},
  url = {https://link.aps.org/doi/10.1103/PhysRevB.100.201106}
}

@article{been2021trends,
  title = {Electronic Structure Trends Across the Rare-Earth Series in Superconducting Infinite-Layer Nickelates},
  author = {Been, Emily and Lee, Wei-Sheng and Hwang, Harold Y. and Cui, Yi and Zaanen, Jan and Devereaux, Thomas and Moritz, Brian and Jia, Chunjing},
  journal = {Phys. Rev. X},
  volume = {11},
  issue = {1},
  pages = {011050},
  numpages = {17},
  year = {2021},
  month = {Mar},
  publisher = {American Physical Society},
  doi = {10.1103/PhysRevX.11.011050},
  url = {https://link.aps.org/doi/10.1103/PhysRevX.11.011050}
}

@article{nomura2019formation,
  title = {Formation of a two-dimensional single-component correlated electron system and band engineering in the nickelate superconductor ${\mathrm{NdNiO}}_{2}$},
  author = {Nomura, Yusuke and Hirayama, Motoaki and Tadano, Terumasa and Yoshimoto, Yoshihide and Nakamura, Kazuma and Arita, Ryotaro},
  journal = {Phys. Rev. B},
  volume = {100},
  issue = {20},
  pages = {205138},
  numpages = {11},
  year = {2019},
  month = {Nov},
  publisher = {American Physical Society},
  doi = {10.1103/PhysRevB.100.205138},
  url = {https://link.aps.org/doi/10.1103/PhysRevB.100.205138}
}

@article{foyevtsova2023distinct,
  title = {Distinct electridelike nature of infinite-layer nickelates and the resulting theoretical challenges to calculate their electronic structure},
  author = {Foyevtsova, Kateryna and Elfimov, Ilya and Sawatzky, George A.},
  journal = {Phys. Rev. B},
  volume = {108},
  issue = {20},
  pages = {205124},
  numpages = {11},
  year = {2023},
  month = {Nov},
  publisher = {American Physical Society},
  doi = {10.1103/PhysRevB.108.205124},
  url = {https://link.aps.org/doi/10.1103/PhysRevB.108.205124}
}

@article{wei2023superconducting,
title={Superconducting Nd1- x Eu x NiO2 thin films using in situ synthesis},
  author={Wei, Wenzheng and Vu, Dung and Zhang, Zhan and Walker, Frederick J and Ahn, Charles H},
  journal={Science Advances},
  volume={9},
  number={27},
  pages={eadh3327},
  year={2023},
  publisher={American Association for the Advancement of Science},
doi = {10.1126/sciadv.adh3327},
}

@article{ortiz2022magnetic,
  title = {Magnetic correlations in infinite-layer nickelates: An experimental and theoretical multimethod study},
  author = {Ortiz, R. A. and Puphal, P. and Klett, M. and Hotz, F. and Kremer, R. K. and Trepka, H. and Hemmida, M. and von Nidda, H.-A. Krug and Isobe, M. and Khasanov, R. and Luetkens, H. and Hansmann, P. and Keimer, B. and Sch\"afer, T. and Hepting, M.},
  journal = {Phys. Rev. Res.},
  volume = {4},
  issue = {2},
  pages = {023093},
  numpages = {19},
  year = {2022},
  month = {May},
  publisher = {American Physical Society},
  doi = {10.1103/PhysRevResearch.4.023093},
  url = {https://link.aps.org/doi/10.1103/PhysRevResearch.4.023093}
}

@article{fowlie2022intrinsic,
  title = {Intrinsic magnetism in superconducting infinite-layer nickelates},
  author = {Fowlie, J. and Hadjimichael, M. and Martins, M. M. and Li, D. and Osada, M. and Wang, B. Y. and Zeng, S. W. and Lu, H. and Tam, C. C. and J. Pelliciari and others},
  journal = {Nature Physics},
  volume = {18},
  pages = {1043--1047},
  year = {2022},
  doi = {10.1038/s41567-022-01684-y}
}

@article{plashkevych2000validity,
  title={On the validity of the equivalent cores approximation for computing X-ray photoemission and photoabsorption spectral bands},
  author={Plashkevych, Oleksandr and Privalov, Timofei and {\AA}gren, Hans and Carravetta, Vincenzo and Ruud, Kenneth},
  journal={Chemical Physics},
  volume={260},
  number={1-2},
  pages={11--28},
  year={2000},
  publisher={Elsevier},
  doi     = {10.1016/S0301-0104(00)00171-3}
}

@article{elsasser2001density,
  title={Density-functional modelling of core-hole effects in electron energy-loss near-edge spectra},
  author={Els{\"a}sser, C and K{\"o}stlmeier, S},
  journal={Ultramicroscopy},
  volume={86},
  number={3-4},
  pages={325--337},
  year={2001},
  publisher={Elsevier},
  doi     = {10.1016/S0304-3991(00)00123-6}
}

@misc{verhoff2026orbital,
      title={Orbital character and photoemission signatures of the A-pocket in infinite-layer nickelates}, 
      author={Leonard M. Verhoff and Michael Seidl and Liang Si and Karsten Held},
      year={2026},
      eprint={2609.21665},
      archivePrefix={arXiv},
      primaryClass={cond-mat.str-el},
      url={https://arxiv.org/abs/2609.21665}, 
}

\newpage

\appendix

\section{Appendix A: Method Details}
\label{App:methods}

\textit{Computational Details} -- All DFT calculations were based on the Vienna ab initio simulation package (VASP) with the projector-augmented wave method~\cite{kresse1999ultrasoft}.  A relatively high plane-wave cutoff energy of 520 eV is used, and an $8\times 8\times 6$ $k$-grid is used for $\sqrt{2}\times \sqrt{2}\times 2$ supercell.  All results come with full structural relaxation where energies and forces are converged to $10^{-6}$ eV and $10^{-3}$ eV/\AA, respectively.  The strongly-constrained-and-appropriately-normed (SCAN) semilocal density functional \cite{sun2015strongly} is used in all calculations.  Spin-orbit coupling effects were included self-consistently.  
Maximally localized Wannier functions ~\cite{marzari1997maximally} consisting of all Ni-$d$, Ni-$p_z$, O-$p$, Nd(Eu, La)-$d$, and Nd(Eu, La)-$f$ orbitals were extracted from our DFT calculations using Wannier90~\cite{pizzi2020wannier90}.
To enable direct comparison with experimental ARPES measurements of the Fermi surface, we employ the standard band unfolding technique ~\cite{ku2010unfolding,brouet2012impact} for all electronic structures, which projects the band structure of a large supercell onto the Brillouin zone of the primitive unit cell. This approach has been shown to qualitatively reproduce spectral intensities observed in ARPES experiments across a wide range of materials~\cite{lin2011one, medeiros2014effects, tomic2014unfolding, jin2024first,jin2025interlayer}.

\textit{Experimental Details} -- 
6nm Nd$_{0.75}$Eu$_{0.25}$NiO$_2$ thin film was grown on (LaAlO$_3$)$_{0.3}$(Sr$_2$TaAlO$_6$)$_{0.7}$ (LSAT) substrate using molecular beam epitaxy (MBE) following the method described in Ref.~\cite{wei2023superconducting}. The sample is superconducting with an onset of $T_c\sim 21K$. Ni K-edge X-ray absorption spectroscopy (XAS) measurements were performed at the Beamline for Materials Measurement (BMM) at NSLS-II, Brookhaven National Laboratory. The incident x-ray beam was generated by a three-pole wiggler source and conditioned using a collimating mirror, a Si(111) double-crystal monochromator, and toroidal/harmonic rejection mirrors to provide monochromatic, focused light at the sample position. Samples were mounted on the standard multi-position sample wheel, allowing sample positions either parallel or perpendicular to the electric field vector. Fluorescence from the samples was collected with a seven-element silicon drift detector. Polarization-dependent spectra were acquired by rotating the sample with respect to the electric field vector. A Ni reference foil was measured before each measurement for edge energy calibration.

Data reduction was carried out using custom MATLAB program. Intensities from individual detector channels were averaged and normalized to the incident beam intensity, followed by subtraction of a linear pre-edge background. Repeated scans were grouped according to polarization geometry and averaged for better signal-to-noise ratio. To find the absorption edge energy, the derivative of the spectrum from Ni reference foil scan was computed, and the edge energy $E_0$ was identified from the derivative maximum. The resulting in-plane and out-of-plane spectra were then aligned and scaled for direct comparison with DFT $Z+1$ simulations of the corresponding orbital-projected density of states.

%%%%%%%%%%% FIGURE %%%%%%%%%%%%%%%%%%%%%%%%%%%%%%%%%%%
\begin{figure*}
\begin{center}
\includegraphics[scale=0.18]{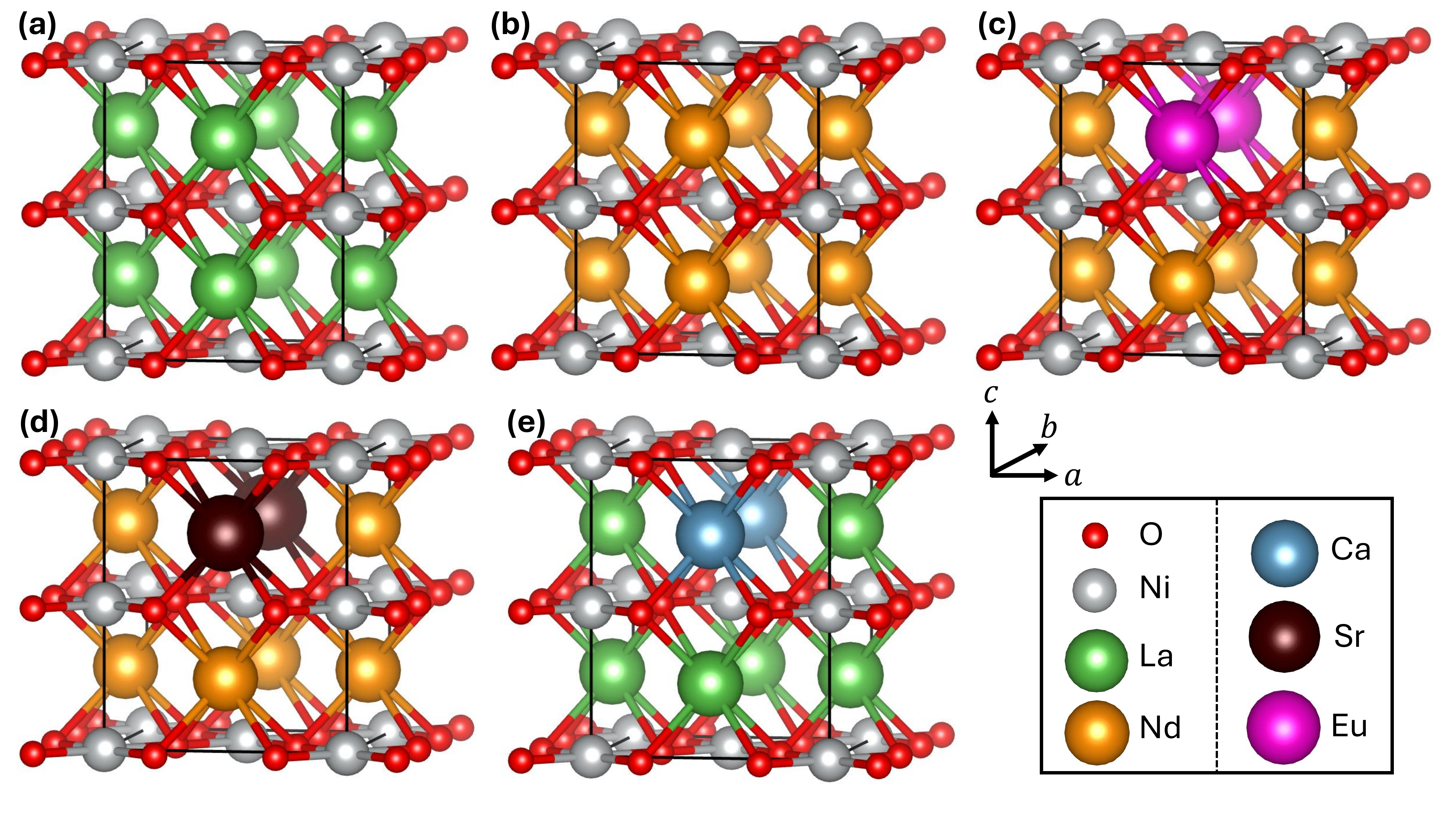}
\end{center}
\caption{  
The relaxed DFT crystal structures of (a) LaNiO$_2$, (b) NdNiO$_2$, (c) Nd$_{0.75}$Eu$_{0.25}$NiO$_2$, (d) Nd$_{0.75}$Sr$_{0.25}$NiO$_2$, and (e) La$_{0.75}$Ca$_{0.25}$NiO$_2$. 
}
\label{fig:supp_crystal}
\end{figure*}
%%%%%%%%%%%%%%%%%%%%%%%%%%%%%%%%%%%%%%%%%%%%%%%%%%%%%%

\section{Appendix B: Relaxed Crystal Structures}
\label{App:crystal}
Figure~\ref{fig:supp_crystal} shows the relaxed DFT crystal structures for the five compounds considered in this work, namely LaNiO$_2$, NdNiO$_2$, Nd$_{0.75}$Eu$_{0.25}$NiO$_2$, Nd$_{0.75}$Sr$_{0.25}$NiO$_2$, and La$_{0.75}$Ca$_{0.25}$NiO$_2$. The parent compounds LaNiO$_2$ and NdNiO$_2$ retain the characteristic infinite-layer structure, consisting of square-planar NiO$_2$ layers separated by $A$-site cation layers. For the substituted compounds, one of the four $A$-site atoms in the $\sqrt{2}\times\sqrt{2}\times2$ supercell is replaced by Eu, Sr, or Ca, respectively.

The NiO$_2$ planes remain structurally similar across the full series, which explains why the Ni-$d_{x^2-y^2}$ and O-$p_\sigma$ bands show similar dispersions in the main text. The main structural differences arise in the spacer layers, where the ionic size and valence of La, Nd, Eu, Sr, and Ca modify the local environment and the relative energy of the rare-earth-derived orbitals. These structural variations are important for the detailed position of rare-earth $d$ and $f$ bands, but they do not change the main conclusion that the A-point electron pocket is robustly associated with the Ni-$p_z$ orbital.

%%%%%%%%%%% FIGURE %%%%%%%%%%%%%%%%%%%%%%%%%%%%%%%%%%%
\begin{figure*}
\begin{center}
\includegraphics[scale=0.4]{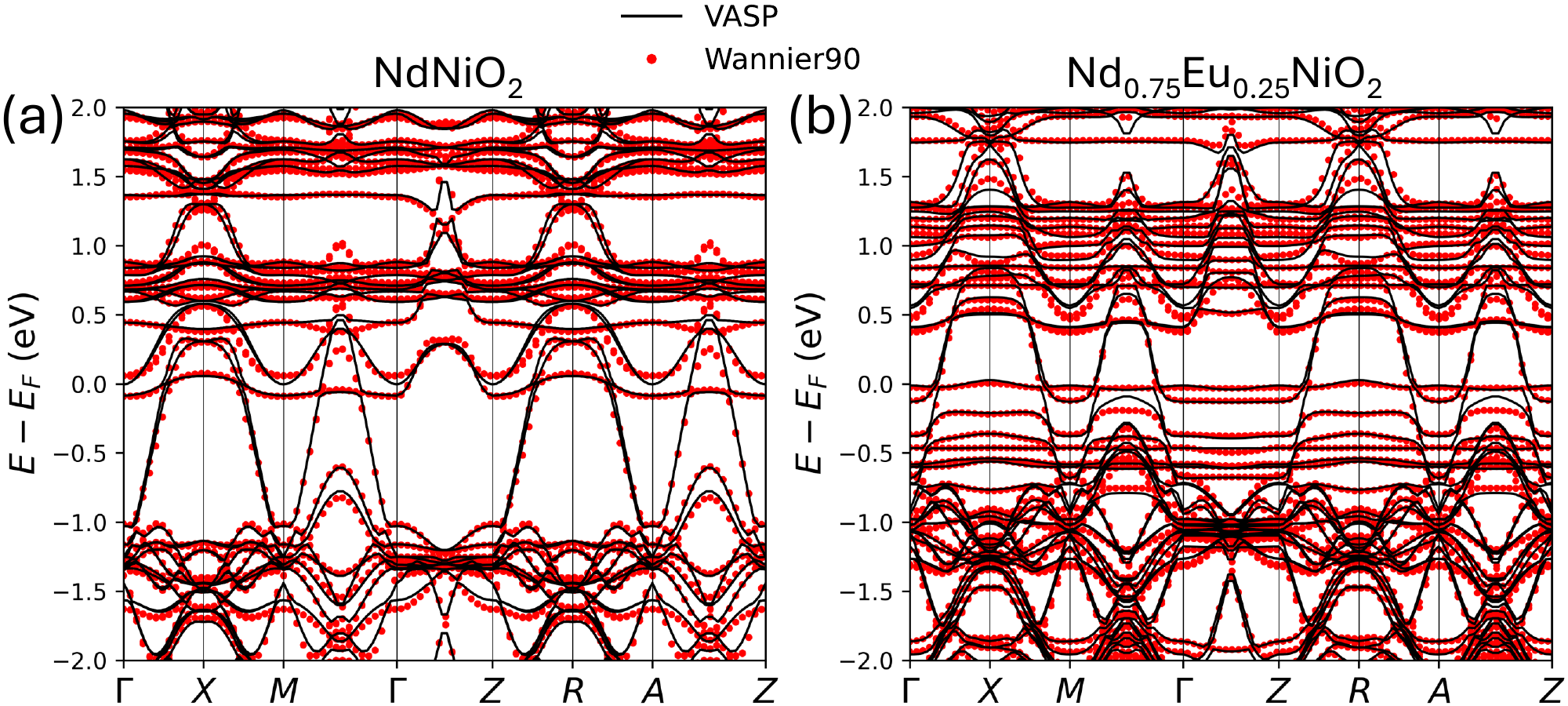}
\end{center}
\caption{  
Comparison between the DFT band structures given by VASP (in black solid curves) and the Wannier model results from Wannier90 (in red dots). (a) NdNiO$_2$ results and (b) Nd$_{0.75}$Eu$_{0.25}$NiO$_2$ results.  Both band structures are not unfolded but plotted in the same primitive cell $k$-path as the one in the main text. 
}
\label{fig:supp_wannier}
\end{figure*}
%%%%%%%%%%%%%%%%%%%%%%%%%%%%%%%%%%%%%%%%%%%%%%%%%%%%%%

\section{Appendix C: Validation of the Wannier Hamiltonian}
\label{App:wannier}
To verify the accuracy of the Wannier representation, we compare the original VASP band structures with the bands reconstructed from the full Wannier Hamiltonian. Figure~\ref{fig:supp_wannier} shows this comparison for NdNiO$_2$ and Nd$_{0.75}$Eu$_{0.25}$NiO$_2$. The VASP bands are shown as black solid curves, while the Wannier-interpolated bands are shown as red dots.

The agreement is excellent over the energy range relevant to the low-energy electronic structure. In particular, the Wannier Hamiltonian accurately captures the bands near the Fermi level, including the quasi-two-dimensional Ni-$d_{x^2-y^2}$ band, the Ni-$d_{z^2}$-derived band near $\Gamma$, the rare-earth-derived bands, and the strongly dispersive band forming the A-point electron pocket. This validates the use of the Wannier basis for orbital decomposition and for constructing the reduced five-band model discussed in the main text.

For Nd$_{0.75}$Eu$_{0.25}$NiO$_2$, the agreement remains good despite the larger number of bands introduced by Eu substitution. The nearly flat Eu-$4f$ states are also represented in the full Wannier model. This confirms that the Wannierization is sufficiently accurate for both parent and chemically substituted systems.

\section{Appendix D: K-edge Transition Matrix Elements}

Here we compare the polarization dependence and intensity of $s\rightarrow p$ and $s\rightarrow d$ K-edge transitions for Ni.  The main conclusion that $s\rightarrow d$ transitions will have very weak (close to vanishing) transition strength both from the polarization dependence as well as in terms of magnitude of transition matrix elment.

At the K-edge, for a photon with wavevector $\bf k$, photon-electron matrix element involves the operator $T = e^{i{\mathbf k}\cdot {\mathbf r}}\boldsymbol{\epsilon}\cdot {\mathbf r}$ where $\boldsymbol{\epsilon}$ is the electric field polarization vector. Expanding the exponential gives the dipole and quadrupole transition operators 
\begin{equation}
\hat T \simeq \boldsymbol{\epsilon} \cdot \mathbf r
+i(\boldsymbol{\epsilon} \cdot \mathbf r)
(\mathbf k \cdot \mathbf r),
\end{equation}
with $\boldsymbol{\epsilon} \cdot \mathbf k=0$. 

For the $1s\to 2p_z$ dipole transition, we estimate the matrix element using atomic orbitals that are products of radial and angular functions $R_l(r)Y_{lm}(\theta,\phi)$.  We find
\begin{equation}
M_{p_z}^{(E1)}
=\langle p_z|\boldsymbol{\epsilon} \cdot \mathbf r|s\rangle
=\frac{D_{sp}}{\sqrt{3}}\,\epsilon_z ,
\end{equation}
where the radial integral is $D_{sp}=\int R_p(r)R_s(r) r^3dr$. Thus the intensity is $I_{p_z}\propto |\epsilon_z|^2$: the transition vanishes for purely in-plane polarization and is maximal for out-of-plane polarization.

For a $1s\to 3d_{z^2}$ transition with atomic orbitals, the dipole matrix element vanishes by parity. The quadrupole contribution is
\begin{equation}
\langle d_{z^2}|r_i r_j|1s\rangle
=\frac{D_{sd}}{3\sqrt{5}}
\begin{pmatrix}
-1&0&0\\
0&-1&0\\
0&0&2
\end{pmatrix}_{ij},
\end{equation}
with $D_{sd}=\int R_dR_s r^4dr$. Hence
\begin{equation}
M_{d_{z^2}}^{(E2)}
=\frac{iD_{sd}}{6\sqrt{5}}
(2\epsilon_zk_z-\epsilon_xk_x-\epsilon_yk_y)
=\frac{iD_{sd}}{2\sqrt{5}}\epsilon_zk_z\,,
\end{equation}
where we used $\boldsymbol{\epsilon}\cdot\mathbf k=0$. 
Likewise, for $1s\to 3d_{x^2-y^2}$ quadrupole transition,
\begin{equation}
M_{d_{x^2-y^2}}^{(E2)}
=\frac{iD_{sd}}{2\sqrt{15}}
(\epsilon_xk_x-\epsilon_yk_y),
\end{equation}
which vanishes for oop polarization ($\epsilon_x=\epsilon_y=0$). Thus, within the leading dipole and quadrupole channels, neither $d_{z^2}$ nor $d_{x^2-y^2}$ can produce the oop shoulder near the Fermi level, identifying it with the dipole-allowed $1s\to p_z$ transition.  Furthermore, these transitions are quite weak in comparison to the dipole ones.  The Bohr radius for the $1s$ state of Ni is at most $a_0=2$ pm, so for a photon of energy 8335 eV with wave vector $|\mathbf k|=4.2\times10^{10}\ \mathrm{m}^{-1}$, the relative weight of the quadrupole to the dipole matrix element is small and on the order of $|\mathbf k|a_0\approx 0.08$, which is then squared to obtain an even smaller intensity ratio.

\end{document}